\documentclass[conference]{IEEEtran}

\usepackage{subcaption}
\usepackage{graphicx}
\graphicspath{{figures/}}
\usepackage{todonotes}
\usepackage{titlesec}         
\DeclareMathSizes{10}{9}{6}{5}
\usepackage{lipsum} 
\usepackage{cite}
\usepackage{xspace}
\usepackage{subcaption}
\usepackage[cmex10]{amsmath}
\usepackage{mathtools,amssymb,lipsum}
\usepackage{lettrine}
\usepackage{bm}
\usepackage {algorithm,algorithmic}
\usepackage{array}
\usepackage{url}  
\usepackage{amsthm}
\usepackage{multirow}
\usepackage{color}
\usepackage{epstopdf}
\usepackage{endnotes}
\usepackage{framed}
\usepackage{cool}
\usepackage{enumerate}
\usepackage{url}
\usepackage[subnum]{cases}
\usepackage[nocomma]{optidef}
\usepackage{etoolbox}
\usepackage{amsmath,amssymb,amsfonts}
\usepackage{textcomp}
\usepackage{dblfloatfix}
\begin{document}

\title{\huge HOLA-DISAC: A Hybrid Optimization and Learning Approach for Distributed Integrated Sensing and Communication }
%
%
%

\author{\IEEEauthorblockN{Yan~Kyaw~Tun$^{\dagger}$,~Kitae~Kim$^{\ddagger}$,~Gy\"{o}rgy~D\'{a}n$^{\P}$,~Nguyen~Van~Huynh$^{\S}$,~Sokol~Kosta$^{\dagger}$,~Cedomir~Stefanovic$^{\dagger}$}
\IEEEauthorblockA{$^{\dagger}$Department of Electronic Systems, Aalborg University, A. C. Meyers Vænge 15, 2450 København, Denmark\\
$^{\dagger}$ Electronic and Telecommunication Research Institute (ETRI), Korea\\
$^{\S}$ School of Computer Science and Informatics, University of Liverpool, Liverpool L69 3DR, UK \\ 
$^{\P}$ Division of Network and Systems Engineering, KTH Royal Institute of Technology, Stockholm, Sweden \\ 
} }
\maketitle

\begin{abstract}
In this paper, we investigate a distributed integrated sensing and communication (DISAC) system in which multiple ISAC base stations (ISAC-BSs) cooperatively detect multiple targets while simultaneously providing communication services to communication users. By exploiting spatial diversity and fusing local sensing decisions from geographically distributed ISAC-BSs, the proposed DISAC system aims to enhance the reliability of target detection. We then formulate an optimization problem to maximize the sum rate of communication users in the proposed DISAC system while maintaining sensing performance by optimizing user association, ISAC-BS selection, and beamforming. As the problem is a nonconvex and mixed-integer nonlinear programming problem, we decompose it into two subproblems: (i) beamforming design and (ii) user association and ISAC-BS selection for cooperative target detection. These subproblems are then solved using fractional programming and causal reinforcement learning with counterfactual credit assignment, respectively. Extensive simulations across four network sizes under perfect channel state information (CSI) show that the learned policy satisfies the sensing constraint in every evaluated slot, whereas the sensing constraint satisfaction of reactive baselines falls to at most 35\% at the largest network size. Moreover, the proposed policy achieves a sum rate comparable to or higher than that of the strongest baseline while requiring less than a millisecond for the combinatorial decision-making stage at every evaluated size.
\end{abstract}

\IEEEpeerreviewmaketitle
\section{Introduction}
Integrated Sensing and Communication (ISAC) has been identified by the International Telecommunication Union (ITU) as one of the use cases for sixth-generation (6G) networks \cite{itu2023imt2030}. ISAC enables the integration of target sensing and high-speed data communication functionalities into a common hardware platform, thereby reducing the overall system size and hardware costs. Moreover, such integration improves spectral efficiency by enabling the flexible sharing of spectrum resources between sensing and communication functionalities \cite{liu2022survey}\cite{tun2023ris}. Despite these potential benefits, several challenging issues remain to be addressed. Among them, an important issue is how to efficiently utilize the limited wireless resources, including spectrum and transmission power, while simultaneously satisfying the performance requirements of both functionalities. In particular, communication signals may interfere with sensing signals, degrading target sensing performance, while sensing signals may introduce additional interference to communication users, thereby reducing their achievable data rates. Such mutual interference becomes particularly challenging in multi-user and multi-target sensing scenarios. Furthermore, sensing performance is highly dependent on the propagation conditions and the relative positions of the BS and targets in an ISAC system.  

To address these challenges, cooperative (i.e., distributed) ISAC has emerged as a promising approach to enhancing sensing reliability and coverage. In distributed ISAC (DISAC) systems, multiple geographically distributed devices collaboratively perform sensing tasks, thereby exploiting spatial diversity and alleviating the resource limitations of individual sensing devices in multi-target environments \cite{wei2024deep} \cite{dou2024integrated}. 
In this regard, the authors in \cite{behdad2024multi} developed a cell-free massive Multi-Input Multi-Output (MIMO) ISAC framework in which distributed access points (APs) simultaneously provide communication services to multiple users and perform multi-static sensing of a target to maximize sensing performance while satisfying communication requirements by controlling the power allocation. Similarly, in \cite{demirhan2024cell}, the authors investigated joint sensing and communication beamforming in cell-free ISAC MIMO systems, where multiple distributed APs cooperate to improve target detection performance while providing communication services to multiple users. Although the aforementioned works demonstrate the potential of distributed architectures in balancing communication and sensing performance, their sensing formulations primarily focus on single-target scenarios. Thus, recent studies have further extended distributed ISAC toward multi-target sensing scenarios. The work in \cite{elfiatoure2025multiple} investigated multiple-target detection in an ISAC system, where distributed APs cooperate to improve sensing performance while providing communication services. In \cite{liesegang2025scalable}, a scalable framework for multi-target detection and tracking is proposed that incorporates AP-target association and efficient cooperation among distributed APs. 
These works demonstrate the potential of cooperation among geographically distributed sensing devices in improving sensing performance. 

However, the joint optimization of user association, ISAC-BS selection for cooperative target detection, and beamforming design in the DISAC system remains challenging. In particular, different user association and ISAC-BS selection decisions for cooperative target detection lead to different interference conditions, which must be accounted for in the design of communication and sensing beamforming. From an optimization perspective, the coupling between the discrete association and selection variables and the continuous beamforming variables, through mutual interference and target-detection constraints, yields a nonconvex mixed-integer optimization problem. Furthermore, the joint optimization problem becomes even more challenging when the mobility of communication users is taken into consideration. As users move within the network, their channel conditions with respect to different ISAC-BSs vary over time, necessitating appropriate user reassociation decisions. However, frequent handovers may introduce additional signaling overhead and service interruptions. In this regard, learning-based user association and handover management have been investigated to improve communication performance while reducing handover frequency \cite{alizadeh2024multi}. In particular, imposing a per-user handover budget introduces temporal dependencies among user association decisions, as a handover performed in the current time slot reduces the number of allowable handovers in subsequent time slots. Consequently, the joint optimization problem needs to account for not only the coupling among decision variables within each time slot but also the dependencies among user association decisions across multiple time slots.

\subsection{Research Contributions}
To address the aforementioned challenges in the DISAC system, we propose a hybrid optimization and learning approach, namely HOLA-DISAC, for joint user association, ISAC-BS selection for cooperative target detection, and beamforming design. Our main contributions are summarized as follows: 
\begin{itemize}
    \item We formulate a joint user association, ISAC-BS selection for cooperative target detection, and beamforming design problem over a finite time horizon in the proposed DISAC system. In particular, a per-user handover budget is incorporated into the problem formulation, which introduces temporal dependencies among user association decisions across consecutive time slots. The formulated problem is a nonconvex mixed-integer nonlinear programming (MINLP) problem due to the coupling of discrete and continuous decision variables in both the objective function and the constraints. To make the problem tractable, we decompose the problem into two subproblems: (i) the beamforming design and (ii) the user association and ISAC-BS selection for the cooperative target detection.
    \item We address the beamforming design problem using fractional programming and develop a causal reinforcement learning (RL) approach to handle user association and ISAC-BS selection in cooperative target detection. Specifically, the proposed learning approach assigns individual credit to each communication user via exact counterfactual interventions evaluated using a closed-form surrogate for the beamforming stage. This enables evaluation of alternative user-association decisions without repeatedly invoking the beamforming solver or relying on a learned counterfactual critic. Furthermore, the proposed policy satisfies the association uniqueness and handover budget constraints by construction and determines user association and ISAC-BS selection within a millisecond across all evaluated network configurations.
    \item We conduct extensive simulations across four different network configurations to evaluate the performance of the proposed framework. The numerical results demonstrate that the proposed policy satisfies the sensing constraint in every evaluated time slot, whereas the reactive baselines satisfy it at most $35$\% of the time in the largest network configuration. Furthermore, the proposed policy achieves a sum rate comparable to or higher than that of the strongest reactive baselines while substantially reducing the computational time required for the combinatorial decision-making stage. 
\end{itemize}
 The rest of this paper is structured as follows. Section \ref{Related} summarizes related works. Section \ref{Model} presents the proposed system model. The formulated problem is described in Section \ref{PF}. In Section \ref{SolA}, we present the solution approach. Section \ref{sec:eval} describes the performance evaluation. Finally, Section \ref{con} concludes the paper.

\section{Related Works}
\label{Related}
Several studies have investigated the joint design of communication and sensing functionalities in ISAC systems. In \cite{liu2023snr}, the authors investigated the joint beamforming and reflection design in a reconfigurable intelligent surface (RIS)-assisted ISAC system to maximize the sum rate of communication users while maintaining the required target detection or parameter estimation performance. In \cite{hua2024integrated}, a joint pilot and transmission design was proposed for a communication-centric ISAC system, in which a multi-antenna BS simultaneously performs downlink communication and target detection. Specifically, the pilot matrix, training duration, and transmit beamforming were jointly optimized to improve the probability of target detection while satisfying the communication rate requirement. The authors in \cite{tang2025full} investigated a full-duplex ISAC system equipped with fluid antennas, in which the beamforming vectors, antenna positions, and uplink transmission power were jointly optimized to maximize the communication sum rate under sensing performance and transmission power constraints. Furthermore, in \cite{ding2025movable}, the authors investigated movable antenna-assisted near-field ISAC, in which a full-duplex BS simultaneously serves multiple communication users and senses multiple targets. Although the aforementioned works have demonstrated the potential of ISAC to support both communication and sensing, they primarily consider ISAC systems in which a single BS performs both functions. In such systems, sensing performance is highly dependent on the propagation conditions and the relative positions of the BS and targets. In particular, targets located far from the BS or in unfavorable propagation environments may be difficult to detect reliably. To overcome these limitations, distributed ISAC systems have been investigated, in which multiple geographically distributed nodes cooperatively perform sensing tasks by exploiting spatial diversity.

Thus, the authors in \cite{mao2024communication} investigated the communication–sensing performance region of a cell-free massive MIMO ISAC system under imperfect channel state information (CSI). Different beamforming optimization schemes were developed to characterize the trade-off between communication and sensing performance. In \cite{zhang2024cooperative}, a cooperative beamforming framework was proposed for a multi-cell ISAC system, in which multiple BSs collaboratively detect an unmanned aerial vehicle (UAV) while meeting their users' communication requirements. Furthermore, in \cite{he2025bistatic}, the authors proposed a bistatic-enhanced MIMO ISAC system, in which two ISAC transmitters cooperatively perform communication and target positioning through joint beamforming design. In \cite{lou2024beamforming}, the authors investigated joint transmit and receive beamforming design in a distributed ISAC system incorporating active and passive sensing. Depending on the available backhaul capacity, signal fusion and decision fusion strategies were employed to improve sensing performance while satisfying the communication requirements. In \cite{singh2025target}, a target detection framework was proposed for an orthogonal time-frequency space (OTFS)-aided cell-free MIMO ISAC system in high-mobility vehicular environments. Specifically, the transmission power of distributed APs was optimized to maximize sensing performance while satisfying the quality-of-service (QoS) requirements of communication users. Although the aforementioned distributed ISAC studies have demonstrated the benefits of cooperative sensing, their main focus is on beamforming design, power allocation, and sensing information fusion. However, the interaction among communication user association, ISAC-BS selection for cooperative multi-target detection, and beamforming design has received limited attention, particularly in dynamic DISAC systems with user mobility. Moreover, when the mobility of communication users is taken into consideration, user association decisions need to be updated according to time-varying channel conditions. In this regard, the authors in \cite{zaher2023soft} proposed distributed algorithms for joint pilot assignment and AP-user association in millimeter-wave cell-free massive MIMO networks to reduce unnecessary association and pilot changes. In \cite{ammar2025handoff}, a deep reinforcement learning (DRL)-based handover management framework was proposed for user-centric cell-free massive MIMO networks. Specifically, a soft actor-critic algorithm was employed to balance the achievable communication rate and handover overhead by incorporating a handover penalty into the reward function. However, these studies primarily focus on communication performance and handover management without considering the sensing performance requirements of distributed ISAC systems.

Different from the aforementioned works, in this paper, we jointly investigate user association, ISAC-BS selection for cooperative multi-target detection, and beamforming design in a DISAC system over a finite time horizon. In particular, we incorporate a per-user handover budget into the joint optimization problem, thereby accounting for the temporal dependencies among user association decisions. To address the coupling between the discrete association and selection variables and the continuous beamforming variables, we propose a hybrid optimization and learning approach that combines fractional programming and causal reinforcement learning with counterfactual credit assignment.

\begin{figure}[t!]
	\centering
	\includegraphics[width=9.7cm, height=6cm]{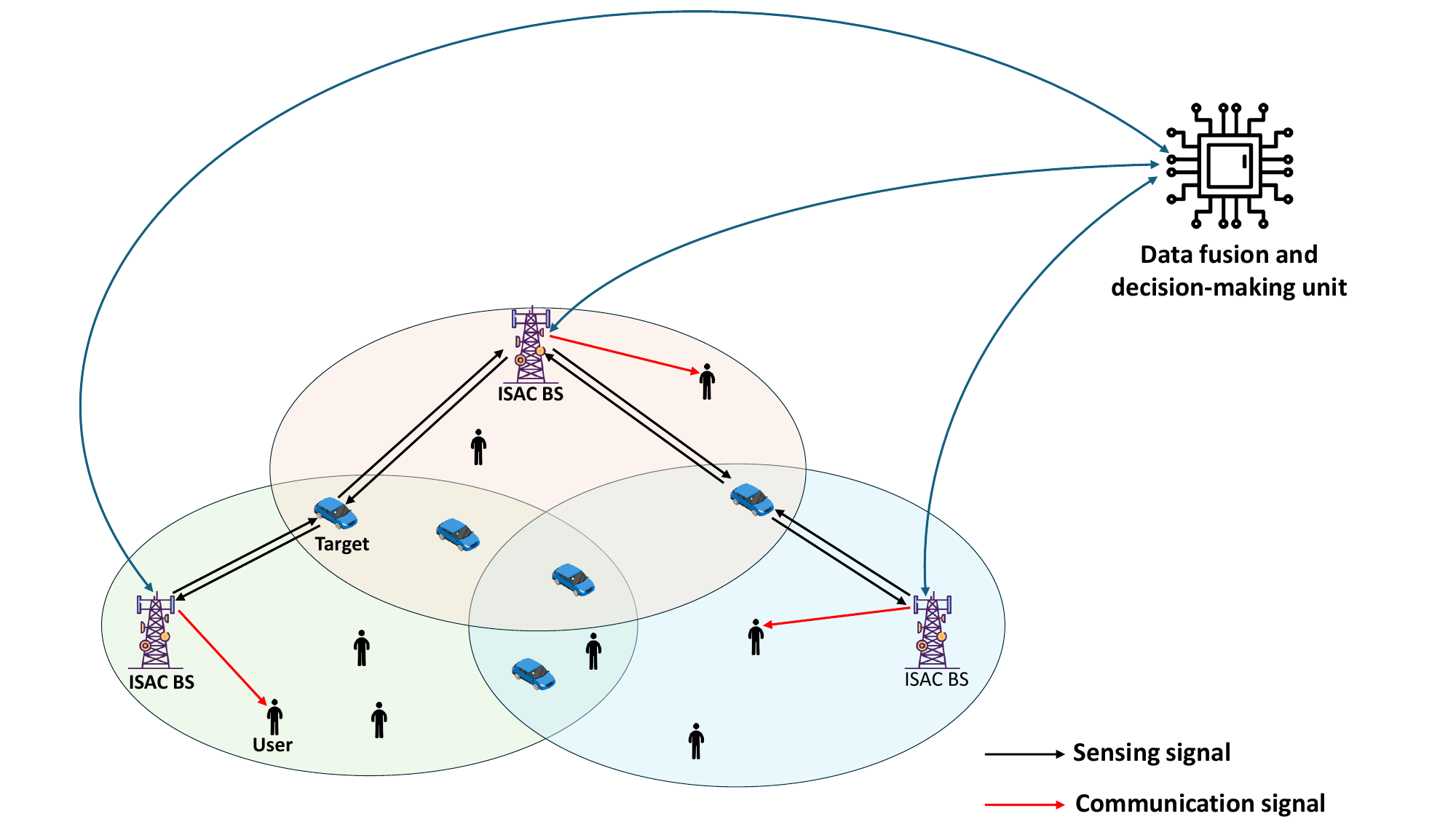}
	\caption{The proposed system model.}
	\label{fig:system_model}
\end{figure}
\section{System Model}
\label{Model}
\subsection{Network Architecture and Signal Model}
\label{Architecture}
We consider a distributed integrated sensing and communication (DISAC) system, as illustrated in Fig. 1. The system consists of a set $\mathcal{K} = \{1, 2, \dots, K \}$ of ISAC-BSs, each equipped with $M$ transmit and receive antennas (i.e., $M = M_t = M_r$), that cooperatively detect a set  $\mathcal{S} = \{1, 2, \dots, S\}$ of targets (e.g., vehicles) over a period $T$ of time. For simplicity, we discretize the time period into $N$ time slots of duration $\tau$ each. At the beginning of each time slot, the $K$ ISAC-BSs cooperatively sense a set of candidate locations of potential targets, such as a surveillance grid over a road intersection, using ISAC signals to detect the presence or absence of a target at each location. The set of candidate locations is known in advance, whereas the presence of a target at a location is unknown and must be detected. With a slight abuse of terminology, we refer to candidate location $s$ as target $s$ throughout the paper. Then, all sensing data are sent to a centralized controller at the network's edge for fusion and processing to support further decision-making. Meanwhile, ISAC-BSs also serve a set  $\mathcal{U} = \{1, 2, \dots, U\}$ of communication users and must meet their quality-of-service (QoS) requirements. 

In the proposed DISAC model, at each time slot $n$, each ISAC-BS $k$ simultaneously transmits a communication signal $a_k^u[n]$ and a sensing signal $A_k^s[n]$. Then, according to \cite{liu2022survey} and \cite{dong2022sensing}, we adopt the following assumptions:
\begin{itemize}
    \item There is no correlation between communication and sensing signals, i.e., $\mathbb{E} \left(a_k^u[n]A_k^s[n] \right) =\mathbb{E} \left(a_k^u[n]\right) \mathbb{E} \left(A_k^s[n]\right) = 0 $.
    \item There is no correlation between the communication signals of different users, i.e., $\mathbb{E} \left(\mathbf{a}\mathbf{a}^\dagger\right) = \mathbf{I}$, where $(.)^\dagger$ represents the Hermitian transpose of the matrices, $\mathbf{I}$ is the identity matrix, and $\mathbf{a} = \left[a_k^1[n], a_k^2[n], ..., a_k^U[n]\right]^T$. 
    \item Both communication and sensing signals adhere to generalized stationary stochastic processes with zero mean.
\end{itemize}

\subsection{Communication Model}
Let $\boldsymbol{c}[n] \in \mathbb{R}^{|U| \times |K|} $ be the association matrix of all communication users, $|U|$, in the proposed DISAC system over all ISAC-BSs, $|K|$, at time slot $n$. Then, the element of the association matrix can be defined as
\begin{equation}
c_k^u [n] = {\begin{cases} 1, & \text{if user}\; u \; \text{is associated with ISAC-BS } \; k, \\ &  \text{at time slot} \; n, \\ 0, & \text{otherwise}. \end{cases}} 
\end{equation}
If user $u$ is associated with ISAC-BS $k$ at time slot $n$, the received signal can be described as in (\ref{eq2}), where $\mathbf{g}_k^u[n] \in \mathbb{C}^{M \times 1}$ is the transmission beamforming of $a_k^u[n]$, and $\mathbf{h}_k^u \in \mathbb{C}^{M \times 1} $ is the channel gain between ISAC-BS $k$ and user $u$, which depends on the distance between ISAC-BS and user, and the transmit steering vector $[1, e^{-j \frac{2\pi d}{\lambda}\sin(\phi_{k,n}^u)}, \dots,  e^{-j \frac{2\pi (M-1)d}{\lambda}\sin(\phi_{k,n}^u)}]^T$, in which $\lambda$ is the wavelength, and $d$ is the antenna separation.
\begin{figure*}
\begin{equation}
\begin{split}
    & y_k^u[n]  =  \underbrace{(\mathbf{h}_k^u)^\dagger[n] \mathbf{g}_k^u[n]}_{\text{Desired signal}}a_k^u[n]+ \underbrace{\sum_{u'=1, u' \neq u}^{U}c_k^{u'}[n](\mathbf{h}_k^u)^\dagger[n]\mathbf{g}_k^{u'}[n]}_{\text{Interference from users associated with BS $k$} (I_k^{u,\textrm{acom}}) } a_k^{u'}[n]
     + \underbrace{\sum_{s=1}^{S}e_k^{s}[n](\mathbf{h}_k^u)^\dagger[n]\mathbf{G}_k^{s}[n]}_{\text{Interference from sensing signals transmitted by ISAC-BS $k$}(I_k^{u,\textrm{asen}}) } A_k^{s}[n]+ \\
     & \underbrace{\sum_{k'=1, k'\neq k}^{K}\sum_{u'=1, u' \neq u}^{U}c_{k'}^{u'}[n](\mathbf{h}_{k'}^u)^\dagger[n]\mathbf{g}_{k'}^{u'}[n]}_{\text{Interference from communication signals transmitted by ISAC-BS $k'$}(I_k^{u,\textrm{rcom}}) }a_{k'}^{u'}[n] + \underbrace{\sum_{k'=1, k'\neq k}^{K}\sum_{s=1}^{S}e_{k'}^{s}[n](\mathbf{h}_{k'}^u)^\dagger[n]\mathbf{G}_{k'}^{s}[n]}_{\text{Interference from sensing signals transmitted by ISAC-BS $k'$}(I_k^{u,\textrm{rsen}}) }A_{k'}^{s}[n] + \text{Noise}
    \end{split} \label{eq2}
\end{equation}
\hrulefill
\end{figure*}

 The signal-to-interference-plus-noise ratio (SINR) of user $u$ associated with ISAC-BS $k$ at time slot $n$ is then given by
\begin{equation}
    \gamma_k^u [n] =\frac{\lvert(\mathbf{h}_k^u)^\dagger[n] \mathbf{g}_k^u[n]\rvert^2 }{I_k^{u,\textrm{acom}}+I_k^{u,\textrm{asen}}+I_k^{u,\textrm{rcom}}+I_k^{u,\textrm{rsen}}+ \sigma^2}, \forall k,u,n,
\end{equation}
where $\sigma^2$ is the additive Gaussian noise power. Finally, the achievable data rate of user $u$ served by ISAC-BS $k$ at time slot $n$ can be expressed as 
\begin{equation}
R_k^u [n] = W \log_2(1+ \gamma_k^u [n]), \forall u \in \mathcal{U}, \forall k \in \mathcal{K}, \forall n \in \mathcal{N}, 
\end{equation}
where $W$ is the available bandwidth. 
\subsection{Sensing Model}
In each time slot, a subset of all ISAC-BSs is used to sense a specific target. Thus, we introduce a binary variable $e_k^{s}[n] \in \{0,1\}$  as the target sensing variable, which represents whether or not ISAC-BS $k$ participates in sensing target $s$ at time slot $n$, i.e., 
\begin{equation}
e_k^s [n] = {\begin{cases} 1, & \text{if ISAC-BS }\; k \; \text{senses target } \; s, \text{at time slot} \\ &   \; n, \\ 0, & \text{otherwise}. \end{cases}} 
\end{equation}
If ISAC-BS  $k$ senses target $s$ at time slot $n$, the echo signal received at ISAC-BS $k$ can be expressed as given in (\ref{eq5}), where $\mathbf{G}_k^s[n] \in \mathbb{C}^{M \times 1}$ is the transmit beamforming of $A_k^s[n]$, and the binary variable $o^s[n] \in \{0,1\}$ indicates whether a target is actually present or absent at location $s$ at time slot $n$, i.e., the ground truth that the detection procedure below aims to infer.
\begin{figure*}[t!]
\begin{equation}
\begin{split}
  Y_k^s[n]    &=  \underbrace{o^s[n]\mathbf{h}_k^s[n](\mathbf{h}_k^s)^\dagger[n] \mathbf{G}_k^s[n]}_{\text{Desired echo signal}}A_k^s[n] + \underbrace{\sum_{s'=1, s' \neq s}^{S}o^{s'}[n]e_k^{s'}[n]\mathbf{h}_k^{s'}[n](\mathbf{h}_k^{s'})^\dagger[n]\mathbf{G}_k^{s'}[n]}_{\text{Interference from sensing signals transmitted by ISAC-BS $k$}(I_k^{s,\textrm{asen}}) } A_k^{s'}[n] + \\
    & \underbrace{\sum_{k'=1, k'\neq k}^{K}\sum_{u=1}^{U}c_{k'}^{u}[n](\mathbf{h}_{k'}^k)^\dagger[n]\mathbf{g}_{k'}^{u}[n]}_{\text{Interference from communication signals transmitted by ISAC-BS $k'$}(I_k^{s,\textrm{rcom}}) } a_{k'}^{u'}[n] + \underbrace{\sum_{k'=1, k'\neq k}^{K}\sum_{s=1}^{S}o^{s'}e_{k'}^{s}[n](\mathbf{h}_{s}^k)[n](\mathbf{h}_{k'}^s)^\dagger[n]\mathbf{G}_{k'}^{s}[n]}_{\text{Interference from sensing signals transmitted by ISAC-BS $k'$}(I_k^{s,\textrm{rsen}}) } A_{k'}^{s}[n] +\\
    &   \text{Noise}
    \end{split} \label{eq5}
\end{equation}

\hrulefill
\end{figure*}
Subsequently, the received sensing SINR of target $s$ at ISAC-BS $k$ at time slot $n$ can be expressed as
\begin{equation}
    \gamma_k^s [n] =\frac{o^s[n]\lVert(\mathbf{h}_k^s[n](\mathbf{h}_k^s)^\dagger[n] \mathbf{G}_k^s[n]\lVert^2 }{I_k^{s,\textrm{asen}}+ I_k^{s,\textrm{rcom}}+I_k^{s,\textrm{rsen}}+ \sigma^2}, \forall k,s,n.
\end{equation}
Upon receiving the echo signal, each ISAC-BS $k$ performs a binary hypothesis test on the sampled echo signal $Y_k^s[n]$, using the received energy $H_k^s[n]=\lVert Y_k^s[n]\rVert^2$ as the test statistic.
According to \cite{dong2022sensing} \cite{sengupta1998fundamentals}, the local detection decision for target $s$ at ISAC-BS $k$ is given by
 \begin{equation}
{\begin{cases} \lVert Y_k^s[n] \rVert^2 > \epsilon, & \; \hat{o}_k^s[n] = 1, \\ \lVert Y_k^s[n] \rVert^2 \leq \epsilon, & \; \hat{o}_k^s[n] = 0, \end{cases}} 
\end{equation}
where \(\epsilon\) denotes the detection threshold. Under the assumption of a scalar zero-mean circularly symmetric complex Gaussian effective echo signal, the normalized test statistic follows a chi-squared distribution with two degrees of freedom. Then, following the Neyman–Pearson criterion, the successful detection probability is given by \cite{dong2022sensing} \cite{sengupta1998fundamentals}.  
\begin{align}
    \mathbb{P}_k^s[n] &= \mathbb{P}( H_k^s[n]>\epsilon|  o^s[n]=1), \\  
    &= 1 - \mathcal{F}_{\chi_2^2}\left(\frac{2\epsilon}{\lVert(\mathbf{h}_k^s[n](\mathbf{h}_k^s)^\dagger[n] \mathbf{G}_k^s[n]\lVert^2 + q_k^s[n]} \right), 
\end{align}   
where $q_k^s[n]= I_k^{s,\textrm{asen}}+ I_k^{s,\textrm{rcom}}+I_k^{s,\textrm{rsen}}+ \sigma^2$, and $ \mathcal{F}_{\chi_f^2}(\cdot)$ denotes the cumulative distribution function (CDF) of a chi-squared random variable with \(f\) degrees of freedom, where \(f=2\) in this work. The CDF can be expressed as
\begin{equation}
 \mathcal{F}_{\chi_f^2}(\cdot) = \frac{1}{2^{f/2}\Gamma(f/2)} \int_{0}^{(\cdot)} v^{\frac{f}{2}-1}e^{\frac{-v}{2}} dv,
\end{equation}
where $\Gamma(.)$ is the gamma function. Then, the detection threshold $\epsilon$ can be expressed as 
\begin{equation}
    \epsilon = \frac{q_k^s[n]}{2} \mathcal{F}^{-1}_{\chi_2^2} (1 - \bar{\mathbb{P}}_k^s[n]), 
\end{equation}
where $\mathcal{F}^{-1}_{\chi_2^2} (\cdot)$ and $\bar{\mathbb{P}}_k^s[n]$ represent the inverse of the CDF and the probability of false alarm, respectively. For notational simplicity, the indices of $\epsilon$ are omitted. Upon obtaining the detection result from the echo signal, each ISAC-BS transmits its result to the data fusion and decision-making (DF-DM) unit at the network's edge using binary phase-shift keying (BPSK) over a binary symmetric reporting channel. Subsequently, at the DF-DM unit, the received binary sensing decisions are combined using the OR fusion rule, under which a target is declared present if at least one of the received decisions indicates its presence. Assuming that the local sensing decisions are conditionally independent given the target state and that the reporting errors are mutually independent and independent of the local sensing decisions, the cooperative detection and false-alarm probabilities for target $s$ at time slot $n$ are expressed as  \cite{abdi2014joint}\cite{zhang2008cooperative},  
\begin{equation}
 \mathbb{P}^s_{\textrm{Sum}}[n] =  1 - \prod_{ k \in \mathcal{K}_s[n] } [\mathbb{P}^s_k[n]\mathbb{P}^e_k[n]+ (1-\mathbb{P}^s_k[n])(1-\mathbb{P}^e_k[n]) ],   
\end{equation}
and 
\begin{equation}
   \bar{\mathbb{P}}^s_{\textrm{Sum} }[n] =  1 - \prod_{k \in \mathcal{K}_s[n]} [\bar{\mathbb{P}}^s_k[n]\mathbb{P}^e_k[n]+ (1-\bar{\mathbb{P}}^s_k[n])(1-\mathbb{P}^e_k[n]) ],   
\end{equation}
where \(\mathcal K_s[n]=\{k\in\mathcal K:e_k^s[n]=1\}\) denotes the ISAC-BS set involved in detecting target $s$ at time slot $n$, and $\mathbb{P}^e_k[n]$ represents the error probability of the reporting channel for ISAC-BS $k$. Furthermore, to evaluate the overall cooperative detection performance, we use the average correct detection probability given by \cite{althunibat2016countering}
\begin{equation}
 \mathbb{P}^s_{\textrm{Avg}} [n] = \mathbb{P}^1 \mathbb{P}^s_{\textrm{Sum}}[n] +  \mathbb{P}^0  (1 - \bar{\mathbb{P}}^s_{\textrm{Sum} }[n]),   
\end{equation}
where \(\mathbb P^1\) and \(\mathbb P^0\) are the prior probabilities of the presence and absence of the target, respectively, with \(\mathbb P^1+\mathbb P^0=1\). We map the average correct detection probability to a detection gain through a concave utility that captures the diminishing marginal value of additional detection confidence. Accordingly, the target detection gain for sensing target $s$ at time slot $n$ is expressed as
\begin{equation}
 Q^s[n] = \log(1+ \mathbb{P}^s_{\textrm{Avg}} [n]).   
\end{equation}
 \section{Problem Formulation}
 \label{PF}
 We consider that the objective is to maximize the sum rate of users by
jointly optimizing user association $\boldsymbol{c}$, ISAC-BS selection for cooperative target detection $\boldsymbol{e}$, and the beamforming vectors for communication and sensing (i.e., $\boldsymbol{g, G}$), while meeting requirements in terms of target detection probability and QoS of each user, subject to the power budget of each ISAC-BS. We thus obtain the following optimization problem  
	\begin{maxi!}[2]                 
		{\boldsymbol{ c, e, g, G}}                               
		{\sum_{n=1}^{N}\sum_{k=1}^{K}\sum_{u=1}^{U} c_k^u[n] R_k^u[n]}{\label{opt:P}}{\textbf{JASB:}} 
		\addConstraint{Q^s [n] \geq Q^{s,\mathbf{min} }[n] , \forall s, \forall n,}    \label{b}
        \addConstraint{R_k^u[n] \geq c_k^u[n] R^{u,\mathbf{min}}_k[n], \forall u, \forall k, \forall n,}    \label{c}
		\addConstraint{\sum_{u=1}^{U} c_k^u[n]\left\lVert\boldsymbol{g}_k^u[n]\right\lVert^2  + \sum_{s=1}^{S}e^s_k[n] \left\lVert\boldsymbol{G}_k^s[n]\right\lVert^2 \leq } \nonumber
        \addConstraint{ \ \ \ \ \ \ \ \ \ \ \ \ \ \ \ \ \ \ \ \ \ \ \ \  \ \ \ \ \ \ \ P_k^{\mathbf{max}}, \forall k, \forall n,} \label{d}
        \addConstraint{\sum_{k=1}^{K} c_k^u[n] = 1, \forall u, \forall n,  }  \label{e}
        \addConstraint{\sum_{u=1}^{U} c_k^u[n] \leq  C_k^{\textrm{thre}} , \forall k, \forall n,}  \label{f}
          \addConstraint{\frac{1}{2}\sum_{n = 2}^{N} \sum_{k = 1}^{K} |c_k^u[n] - c_k^u[n-1]| \leq \Psi_u^{\mathbf{max}}, \forall u,}  \label{g}
        \addConstraint{c_k^u[n] \in \{0,1\}, \forall u, \forall k, \forall n,}  \label{h}
         \addConstraint{e^s_k[n] \in \{0,1\}, \forall s, \forall k, \forall n,}  \label{i}
	\end{maxi!}
where constraint (\ref{b}) guarantees the sensing performance, constraint (\ref{c}) satisfies the QoS constraint of each user, and constraint (\ref{d}) ensures the power budget of each ISAC-BS at each time slot. Furthermore, constraints (\ref{e}) and (\ref{f}) guarantee that each user is associated with exactly one ISAC-BS and each ISAC-BS serves at most \(C_k^{\mathrm{thre}}\) users at each time slot, respectively. Constraint (\ref{g}) limits the maximum number of handovers (i.e., reassociation) that each user can make over the horizon, where the factor one-half accounts for a reassociation changing two entries of the association vector so that $\Psi_u^{\mathbf{max}}$ counts handover events. In (\ref{b}), the detection gain $Q^s[n]$ depends on the cooperating set $\mathcal{K}_s[n]=\{k:e^s_k[n]=1\}$ selected by $\boldsymbol{e}$, and in (\ref{c}) the per-user rate must meet the QoS floor only on the serving link. Finally, constraints (\ref{h}) and (\ref{i}) represent the binary constraints on user association and ISAC-BS selection for target detection. The formulated problem, \textbf{JASB}, is a nonconvex MINLP whose discrete variables yield $K^{UN}2^{KSN}$ candidate solutions, rendering an exhaustive search computationally prohibitive even at the smallest evaluated size.

\section{Solution Approach}
\label{SolA}
Motivated by the structure of \textbf{JASB}, we propose to decompose it into two subproblems: (i) beamforming design and (ii) user association and ISAC-BS selection for cooperative target detection. The first subproblem is addressed using fractional programming, whereas the second is addressed using causal RL. During training, the learning stage relies on a closed-form surrogate of the beamforming stage. At deployment, the fractional programming solver computes the beamformers corresponding to the decisions generated by the second stage. Consequently, the two stages are coupled through the surrogate model rather than through iterative information exchange.
\subsection{Beamforming Design Problem}
In this subsection, we solve the beamforming design problem for both communication and target detection, given user associations $\boldsymbol{c}$ and ISAC-BS selection for cooperative target detection $\boldsymbol{e}$. First, we reformulate the problem by introducing beamformer covariances, represented by positive-semidefinite rank-one matrices defined below. This change of variables enables us to express the SINR as a linear-fractional function of the new variables. We first introduce $\boldsymbol{J}_k^u[n] = \boldsymbol{g}_k^u [n] (\boldsymbol{g}_k^u [n])^\dagger$, and $\boldsymbol{M}_k^s[n] = \boldsymbol{G}_k^s[n] (\boldsymbol{G}_k^s [n])^\dagger$, where $\boldsymbol{J}_k^u[n], \boldsymbol{M}_k^s[n] \succeq 0, \text{rank}(\boldsymbol{J}_k^u[n])= \text{rank}(\boldsymbol{M}_k^s[n]) =1$,  $\mathcal{H}_k^u[n] = \boldsymbol{h}_k^u[n] (\boldsymbol{h}_k^u[n])^\dagger$, $\mathcal{R}_k^u[n](\boldsymbol{J, M}) = W \log_2\left(1+ \frac{\Tr(\mathcal{H}_k^u[n]\boldsymbol{J}_k^u[n])}{\Phi_k^u(\boldsymbol{J, M})} \right)$,  where $\Phi_k^u(\boldsymbol{J, M})= \sum_{u'=1, u' \neq u }^{U} c_k^{u'}[n]\Tr(\mathcal{H}_{k}^u[n] \boldsymbol{J}_{k}^{u'}[n]) + \sum_{s=1}^{S} e^s_k[n] \Tr(\mathcal{H}_{k}^u[n]\boldsymbol{M}_{k}^s[n]) +  \sum_{k'=1, k' \neq k}^{K}\sum_{u=1, u'\neq u }^{U} c_{k'}^{u'}\Tr(\mathcal{H}_{k'}^{u}[n]\boldsymbol{J}_{k'}^{u'}[n]) + \sum_{k'=1, k' \neq k}^{k} \sum_{s=1}^{S}e^s_{k'}[n] \Tr(\mathcal{H}_{k'}^{u}[n] \boldsymbol{M}_{k'}^{s}[n]) + \sigma^2$. Then, we can formulate the beamforming design problem for communication and sensing as
\begin{maxi!}[2]                 
		{\boldsymbol{J, M}}                               
		{\sum_{n=1}^{N}\sum_{k=1}^{K}\sum_{u=1}^{U} c_k^u[n] \mathcal{R}_k^u[n] (\boldsymbol{J,M}) }{\label{opt:P1}}{\textbf{P1:}} 
		\addConstraint{\log(1+ \mathbb{P}^s_{\textrm{Avg}}[n](\boldsymbol{J,M}) )\geq Q^{s,\mathbf{min} }[n], } \nonumber
        \addConstraint{ \ \ \ \ \ \ \ \ \ \ \ \ \ \ \ \ \ \ \ \ \ \ \ \ \ \ \    \forall s, \forall n,}    \label{c1}
         \addConstraint{\mathcal{R}_k^u[n] (\boldsymbol{J, M} ) \geq c_k^u[n] R^{u,\mathbf{min}}_k[n],} \nonumber
         \addConstraint{ \ \ \ \ \ \ \ \ \ \ \ \ \ \ \ \ \ \ \ \ \ \ \ \ \ \ \     \forall u, \forall k, \forall n,}  \label{c2}
	\addConstraint{\sum_{u=1}^{U} c_k^u[n]\Tr(\boldsymbol{J}_k^u[n])  + \sum_{s=1}^{S} e_k^s[n]\Tr(\boldsymbol{M}_k^s[n])\leq} \nonumber
 \addConstraint{ \ \ \ \ \ \ \ \ \ \ \ \ \ \ \ \ \ \ \ \ \ \ \ \ \ \  P_k^{\mathbf{max}},  \forall k, \forall n,}  \label{c3}
 \addConstraint{\boldsymbol{J}_k^u[n], \boldsymbol{M}_k^s[n] \succeq 0, \forall u, \forall s, \forall k, \forall n,}  \label{c4}
 \addConstraint{\text{rank}(\boldsymbol{J}_k^u[n])= \text{rank}(\boldsymbol{M}_k^s[n]) =1,\forall u,s,k,n.}  \label{c5}
	\end{maxi!}
Unfortunately, the optimization variables in \textbf{P1} remain strictly coupled in both the objective function and the constraints (\ref{c1}), (\ref{c2}), and (\ref{c3}). Furthermore, the objective function and constraints (\ref{c1}) and (\ref{c5}) are non-convex. As a result, (\ref{opt:P1}) is still non-convex. To make the problem tractable, we next decompose \textbf{P1} into a beamforming design problem for communication and a beamforming design problem for target detection.
\subsubsection{Beamforming Design Problem for Communication}
For given $\boldsymbol{c}$, $\boldsymbol{e}$, and $\boldsymbol{M}$ we can formulate the beamforming design problem for communication as

\begin{maxi!}[2]                 
		{\boldsymbol{J}}                               
		{\sum_{n=1}^{N}\sum_{k=1}^{K}\sum_{u=1}^{U} c_k^u[n] \mathcal{R}_k^u[n] (\boldsymbol{J}) }{\label{opt:P2}}{\textbf{P2:}}
		\addConstraint{\text{(18b)}, \text{(18c)}, \text{(18d)},}
        \addConstraint{\boldsymbol{J}_k^u[n] \succeq 0, \forall u, \forall k, \forall n,}
          \addConstraint{\text{rank}(\boldsymbol{J}_k^u[n]) =1, \forall u, \forall k, \forall n.}
	\end{maxi!}
Then, by using the Lagrangian dual transformation method \cite{shen2018fractional}, we can reformulate \textbf{P2} as 

\begin{maxi!}[2]                 
		{\boldsymbol{J, \varphi}}                               
		{\begin{aligned} &\sum_{n=1}^{N}\sum_{k=1}^{K}\sum_{u=1}^{U}\Bigg[c_k^u[n]W \Big(\log_2(1+\varphi_k^u[n]) - \frac{\varphi_k^u[n]}{\ln2}\Big) \\ & \  \  \  \  \  \  \  \  \  \  \  \  \  \  \  \  \  \ \       + \frac{\Xi_k^u[n]}{\Omega_k^u[n]}\Bigg]\end{aligned}}{\label{opt:P3}}{\textbf{P3}} 
		\addConstraint{\text{(18b)}, \text{(18c)},  \text{(18d)}, \text{(19c)},  \text{(19d)},  }
        \addConstraint{\varphi_k^u[n] \geq 0 , \forall u, \forall k, \forall n. }
	\end{maxi!}
where $\Xi_k^u[n] = \frac{c_k^u[n]W(1+\varphi_k^u[n]) \Tr(\mathcal{H}_k^u[n]\boldsymbol{J}_k^u[n])}{\ln 2} $, and $\Omega_k^u[n] = \Tr(\mathcal{H}_k^u[n]\boldsymbol{J}_k^u[n])+ \Phi_k^u(\boldsymbol{J, M})$. Furthermore, $\boldsymbol{\varphi}$ denotes the vector of auxiliary variables. \\

\textbf{Theorem 1.} \textit{For fixed $\boldsymbol{J}$ and $\boldsymbol{M}$ the objective of \textbf{P3} is concave in $\varphi_k^u[n]$ and the optimal auxiliary variable is given by}

\begin{equation}
\varphi_k^{u*}[n] = \frac{\Tr(\mathcal{H}_k^u[n]\boldsymbol{J}_k^u[n])}{\Phi_k^u(\boldsymbol{J, M})}, \forall u \in \mathcal{U}, \forall k \in \mathcal{K},\forall n\in \mathcal{N}.
\end{equation} \\

\begin{IEEEproof}
First, for fixed \(\mathbf J\) and \(\mathbf M\), the Lagrangian function of \textbf{P3} is given by
\begin{equation}
\begin{split}
 \mathcal{L} (\boldsymbol{\varphi}, \lambda, \delta, \zeta, \eta, \mu) =&  \sum_{n=1}^{N}\sum_{k=1}^{K}\sum_{u=1}^{U}\Bigg[c_k^u[n]W \Big(\log_2(1+\varphi_k^u[n]) - \frac{\varphi_k^u[n]}{\ln2}\Big)  \\
    & + \frac{\Xi_k^u[n]}{\Omega_k^u[n]}\Bigg]  +  \sum_{n=1}^{N}\sum_{k=1}^{K}\sum_{u=1}^{U} \eta_k^{u,n} (\text{rank}(\boldsymbol{J}_k^u[n]) - 1) \\
&+ \sum_{n=1}^{N}\sum_{k=1}^{K}\sum_{u=1}^{U} \Tr( \zeta_k^{u,n}\boldsymbol{J}_k^u[n]) - \sum_{n=1}^{N}\sum_{k=1}^{K} \delta^{k,n} \\
&\Bigg(\sum_{u=1}^{U} c_k^u[n]\Tr(\boldsymbol{J}_k^u[n])+\sum_{s=1}^{S}e_k^s[n] \Tr(M_k^s[n]) -  \\ 
  & P_k^{\mathbf{max}}\Bigg)
  - \sum_{n=1}^{N}\sum_{k=1}^{K}\sum_{u=1}^{U} \lambda_k^{u,n}\Bigg( c_k^u[n] R^{u,\mathbf{min}}_k[n] - \\  &\mathcal{R}_k^u[n](\boldsymbol{J, M})\Bigg) - \sum_{n=1}^{N}\sum_{s=1}^{S} \mu_s[n]\Big(Q^{s,\mathbf{min} }[n] - \\
	& \log(1+ \mathbb{P}^s_{\textrm{Avg}}[n](\boldsymbol{J,M})) \Big)
\end{split}
\end{equation}
where \(\boldsymbol{\lambda}\), \(\boldsymbol{\delta}\), \(\boldsymbol{\zeta}\), \(\boldsymbol{\eta}\), and \(\boldsymbol{\mu}\) are the Lagrange multipliers associated with constraints (18c), (18d), (19c), (19d), and (18b), respectively, with \(\lambda_k^{u,n}\geq0\), \(\delta^{k,n}\geq0\), \(\boldsymbol{\zeta}_k^{u,n}\succeq0\), \(\eta_k^{u,n}\in\mathbb R\), and \(\mu_s[n]\geq0\). Then, the first-order derivative of the Lagrangian function with respect to $\varphi_k^{u}[n]$ is given by
\begin{equation}
\begin{split}
\frac{\partial \mathcal{L} (\boldsymbol{\varphi}, \lambda, \delta, \zeta, \eta, \mu)}{\partial \varphi_k^{u}[n]} &= \frac{ c_k^u[n]W \Tr(\mathcal{H}_k^u[n]\boldsymbol{J}_k^u[n])}{\Omega_k^u[n] \ln2 } +  \\
& \frac{c_k^u[n]W}{\ln2} \left[\frac{1}{1+\varphi_k^{u}[n]}-1 \right]\leq 0, \ \ \ \ \text{if} \ \ \ \varphi_k^{u}[n] \geq 0.
\end{split}
\end{equation}
When $\varphi_k^{u}[n] > 0$, we have $\frac{\partial \mathcal{L} (\boldsymbol{\varphi}, \lambda, \delta, \zeta, \eta)}{\partial \varphi_k^{u}[n]} =0$. Thus,
\begin{equation}
 \frac{c_k^u[n]W}{\ln2} \left[\frac{1}{1+\varphi_k^{u}[n]}-1 \right] +\frac{ c_k^u[n]W \Tr(\mathcal{H}_k^u[n]\boldsymbol{J}_k^u[n])}{\Omega_k^u[n] \ln2} = 0.  \label{eq:kkt1}
\end{equation}
Finally, we obtain the following result after algebraic operations on (\ref{eq:kkt1}):
\begin{equation}
 \varphi_k^{u*}[n] = \frac{\Tr(\mathcal{H}_k^u[n]\boldsymbol{J}_k^u[n])}{\Phi_k^u(\boldsymbol{J, M})}, \forall u \in \mathcal{U}, \forall k \in \mathcal{K},\forall n\in \mathcal{N}.
\end{equation}
When \(c_k^u[n]=0\), the objective function is independent of \(\varphi_k^u[n]\), and when the desired signal power is zero, \(\varphi_k^{u*}[n]=0\) is optimal. Hence, (25) provides an optimal solution in all cases.
\end{IEEEproof}

Additionally, with the quadratic transform method \cite{shen2018fractional}, we transform \textbf{P3} into the following, more tractable form,
\begin{maxi!}[2]
		{\boldsymbol{J, \varphi, \iota}}                               
		{ \begin{aligned} &\sum_{n=1}^{N}\sum_{k=1}^{K}\sum_{u=1}^{U}c_k^u[n]W\Big(\log_2(1+\varphi_k^u[n]) - \frac{\varphi_k^u[n]}{\ln2}\Big)  \\ &\ \ \ \ \ \ \ \ \ \ \  \  \  + \xi_k^u[n] \end{aligned}}{\label{opt:P4}}{\textbf{P4:}} 
		\addConstraint{\text{(18b)}, \text{(18c)}, \text{(18d)},\text{(19c)}, \text{(19d)}, \text{(20c)}, }
        \addConstraint{\iota_k^u[n] \in \mathbb R, \forall u, \forall k, \forall n,   }
\end{maxi!}
where $\xi_k^u[n]= 2 \iota_k^u[n] \sqrt{\Xi_k^u[n]}- (\iota_k^u[n])^2\Omega_k^u[n]$. \\ 
\textbf{Theorem 2.} \textit{For fixed \(\mathbf J\), \(\mathbf M\), and \(\boldsymbol\varphi\), the optimal value of the auxiliary variable of the quadratic transform is given by}
\begin{equation}
\iota_k^{u*}[n] = \frac{\sqrt{\Xi_k^u[n]}}{\Omega_k^u[n]}, \forall u \in \mathcal{U}, \forall k \in \mathcal{K}, \forall n \in \mathcal{N}.
\end{equation} 
\begin{IEEEproof}
First, for fixed \(\mathbf J\), \(\mathbf M\), and \(\boldsymbol{\varphi}\), the first-order derivative of the quadratic transformation term with respect to \(\iota_k^u[n]\) is given by
\begin{equation}
\frac{\partial\xi_k^u[n]}{\partial\iota_k^u[n]}=2\sqrt{\Xi_k^u[n]}-2\iota_k^u[n]\Omega_k^u[n].
\end{equation}
Furthermore, the second-order derivative is given by
\[
\frac{\partial^2\xi_k^u[n]}{\partial(\iota_k^u[n])^2}=-2\Omega_k^u[n]<0.
\]
Since \(\Omega_k^u[n]>0\), the objective function of P4 is strictly concave in \(\iota_k^u[n]\). At the optimal solution, we have
\begin{equation}
2\sqrt{\Xi_k^u[n]}-2\iota_k^u[n]\Omega_k^u[n] = 0
\end{equation}
By solving (29), we obtain the optimal value of the auxiliary variable as
\begin{equation}
\iota_k^{u*}[n] = \frac{\sqrt{\Xi_k^u[n]}}{\Omega_k^u[n]}, \forall u \in \mathcal{U}, \forall k \in \mathcal{K}, \forall n \in \mathcal{N}.
\end{equation} 
\end{IEEEproof}
However, because of the non-convex rank-one constraints in (19d), \textbf{P4} is still non-convex. By relaxing the rank constraints, we can transform problem \textbf{P4} with respect to $\boldsymbol{J}$ into a standard convex optimization problem that can be solved optimally, as outlined in Algorithm 1. The following result guarantees that the rank relaxation is tight.

\textbf{Theorem 3.} \textit{For the relaxed rank-one constraints, there always exists an optimal rank-one solution $\boldsymbol{J}^*$, which can be determined by examining the Karush-Kuhn-Tucker (KKT) optimality conditions.}
\begin{IEEEproof}
The result follows by analyzing the KKT conditions of the rank-relaxed problem along the same lines as in the Appendix of \cite{mu2021simultaneously}.
\end{IEEEproof}


\begin{algorithm}[t!]
\caption{\strut Beamforming Design for Communication}
\label{alg:comm_BF}
\renewcommand{\algorithmicrequire}{\textbf{Input:}}
\renewcommand{\algorithmicrequire}{\textbf{Input:}}
\renewcommand{\algorithmicensure}{\textbf{Output:}}
\renewcommand{\algorithmicensure}{\textbf{Output:}}
\begin{algorithmic}[1]
\REQUIRE Association $\boldsymbol{c}$, sensing selection $\boldsymbol{e}$, and sensing covariances $\boldsymbol{M}$;
\ENSURE Communication covariances $\boldsymbol{J}^{*}$;
\STATE \textbf{Initialization:} $\hat{t}=0$ and feasible solutions $(\boldsymbol{J}^{0},\boldsymbol{\varphi}^{0},\boldsymbol{\iota}^{0})$;
\REPEAT
  \STATE Given $\boldsymbol{J}^{\hat{t}}$ and $\boldsymbol{\varphi}^{\hat{t}}$, find $\boldsymbol{\iota}^{\hat{t}+1}$;
  \STATE Given $\boldsymbol{J}^{\hat{t}}$ and $\boldsymbol{\iota}^{\hat{t}+1}$, find $\boldsymbol{\varphi}^{\hat{t}+1}$;
  \STATE Given $\boldsymbol{\iota}^{\hat{t}+1}$ and $\boldsymbol{\varphi}^{\hat{t}+1}$, find $\boldsymbol{J}^{\hat{t}+1}$;
  \STATE Update $\hat{t}=\hat{t}+1$;
\UNTIL{The objective function converges;}
\STATE \textbf{return}  $\boldsymbol{J}^{\hat{t}}.$
\end{algorithmic}
\end{algorithm}

\subsubsection{Beamforming Design Problem for Sensing}  
For given $\boldsymbol{c}$, $\boldsymbol{e}$, and $\boldsymbol{J}$ we can formulate the beamforming design problem for sensing as  
\begin{maxi!}[2]                 
		{\boldsymbol{M}}                               
		{\sum_{n=1}^{N}\sum_{k=1}^{K}\sum_{u=1}^{U} c_k^u[n] \mathcal{R}_k^u[n] (\boldsymbol{M}) }{\label{opt:P5}}{\textbf{P5:}}
		\addConstraint{\text{(18b)}, \text{(18c)}, \text{(18d)},}
        \addConstraint{\boldsymbol{M}_k^s[n] \succeq 0, \forall s, \forall k, \forall n,}
          \addConstraint{\text{rank}(\boldsymbol{M}_k^s[n]) =1, \forall s, \forall k, \forall n.}
	\end{maxi!}
Problem \textbf{P5} has a non-convex objective function and non-convex constraints. We thus introduce the nonnegative auxiliary variable \(\Delta_k^u[n]\), which represents a lower bound on the SINR, and use it to reformulate \textbf{P5} into
\begin{maxi!}[2]                 
		{\boldsymbol{M, \Delta}}                               
		{\sum_{n=1}^{N}\sum_{k=1}^{K}\sum_{u=1}^{U} c_k^u[n]W \log_2(1 + \Delta_k^u[n]) }{\label{opt:P6}}{\textbf{P6:}}
		\addConstraint{\text{(18b)}, \text{(18c)}, \text{(18d)}, \text{(31c)}, \text{(31d)},}
        \addConstraint{\Tr(\mathcal{H}_k^u[n]\boldsymbol{J}_k^u[n]) \geq \Delta_k^u[n] \Phi_k^u(\boldsymbol{J, M}), \forall u,k,n.   }
        \addConstraint{\Delta_k^u[n] \geq 0, \ \ \  \forall u,k,n.   }
	\end{maxi!}
Then, we replace the bilinear term \(\Delta_k^u[n]\Phi_k^u(\mathbf J,\mathbf M)\) in the non-convex constraint (32c) by its convex upper bound, which gives the convex restriction
\begin{equation}
    \Tr(\mathcal{H}_k^u[n]\boldsymbol{J}_k^u[n]) \geq \frac{(\Phi_k^u(\boldsymbol{J, M}))^2}{2\Theta_k^u[n]} + \frac{(\Delta_k^u[n])^2\Theta_k^u[n]}{2}.
\end{equation}
This upper bound holds for any positive \(\Theta_k^u[n]\), with equality achieved when $\Theta_k^u[n] = \frac{ \Phi_k^u(\boldsymbol{J, M})}{\Delta_k^u[n]}, \Delta_k^u[n] > 0 $. At each iteration, \(\Theta_k^u[n]\) is updated using the solutions obtained in the previous iteration and kept fixed during the subsequent optimization. For links with zero desired signal power, \(\Delta_k^u[n]\) is set to zero, and constraint (33) is omitted for the corresponding links. For the remaining links, \(\Delta_k^u[n]\) is initialized with feasible positive values. We can now obtain a restricted formulation of \textbf{P6} as
\begin{maxi!}[2]                 
		{\boldsymbol{M, \Delta}}                               
		{\sum_{n=1}^{N}\sum_{k=1}^{K}\sum_{u=1}^{U} c_k^u[n] W\log_2(1 + \Delta_k^u[n]) }{\label{opt:P7}}{\textbf{P7:}}
		\addConstraint{\text{(18b)}, \text{(18c)}, \text{(18d)}, \text{(31c)}, \text{(31d)}, \text{(32d)},  \text{(33)}.}
	\end{maxi!}
We relax the rank constraints in \textbf{P7} as we did in \textbf{P4} to solve the beamforming design. The resulting subproblem is addressed iteratively using a numerical optimization solver, as outlined in Algorithm 2. The auxiliary parameters are updated at each iteration until the objective function converges according to a prescribed stopping criterion. Most of the computation time is spent in the optimization solver, and the measured per-slot computation time increases from 2.7 s for the smallest network size to 280 s for the largest.


\begin{algorithm}[t!]
\caption{\strut Beamforming Design for Sensing}
\label{alg:sens_BF}
\renewcommand{\algorithmicrequire}{\textbf{Input:}}
\renewcommand{\algorithmicrequire}{\textbf{Input:}}
\renewcommand{\algorithmicensure}{\textbf{Output:}}
\renewcommand{\algorithmicensure}{\textbf{Output:}}
\begin{algorithmic}[1]
\REQUIRE  Association $\boldsymbol{c}$, sensing selection $\boldsymbol{e}$, and communication
covariances $\boldsymbol{J}$;
\ENSURE Sensing covariances $\boldsymbol{M}^{*}$;
\STATE \textbf{Initialization:} $\hat{t}=0$ and feasible solutions $(\boldsymbol{M}^{0},\boldsymbol{\Delta}^{0})$;
\REPEAT
  \STATE Given $\boldsymbol{M}^{\hat{t}}$ and $\boldsymbol{\Delta}^{\hat{t}}$, find $\boldsymbol{\Theta}^{\hat{t}+1}$;
  \STATE Given $\boldsymbol{\Theta}^{\hat{t}+1}$, find $\boldsymbol{M}^{\hat{t}+1}$ and $\boldsymbol{\Delta}^{\hat{t}+1}$;
  \STATE Update $\hat{t}=\hat{t}+1$;
\UNTIL{The objective function converges;}
\STATE \textbf{return} $\boldsymbol{M}^{\hat{t}}$.
\end{algorithmic}
\end{algorithm}


\subsection{User Association and ISAC-BS Selection for Cooperative Target Detection}
For any user association and ISAC-BS selection decisions (i.e., $\boldsymbol{c, e}$), the beamforming stage described in the preceding subsection computes the corresponding rates and detection gains. We now formulate the user association and ISAC-BS selection problem as

	\begin{maxi!}[2]                 
		{\boldsymbol{ c, e}}                               
		{\sum_{n=1}^{N}\sum_{k=1}^{K}\sum_{u=1}^{U} c_k^u[n] R_k^u[n]}{\label{opt:P8}}{\textbf{P8:}}
		\addConstraint{\text{(17b)}, \text{(17c)},\text{(17e)-(17i)}. }
	\end{maxi!}
    
Problem \textbf{P8} is a combinatorial optimization problem as it involves binary decision variables. Furthermore, observe that the handover constraint (\ref{g}) couples decisions across consecutive time slots because a user that exhausts its handover budget cannot adapt its association in response to later channel variations. Therefore, each association decision must account for future channel states, which prevents independent per-slot optimization.

\subsubsection{MDP Formulation}
The complexity of the problem and the coupling between time slots motivate us to seek an approximate solution using a learning-based approach. Specifically, we propose to formulate \textbf{P8} as a finite-horizon constrained Markov decision process (MDP) and solve it using a policy-gradient method with counterfactual credit assignment. We satisfy (\ref{e}) and (\ref{g}) by construction, treat (\ref{b}) through a reward penalty, and leave (\ref{c}) to the beamforming stage. The novelty lies in the exact counterfactual credit assignment with respect to the beamforming surrogate described in Section~V-B3 rather than in the use of RL itself. At time slot \(n\), the agent receives the following observation:
\begin{equation}
s[n]=\big(\boldsymbol{H}[n],\ \boldsymbol{c}[n-1],\ n/N\big), \label{eq:state}
\end{equation}
where \(\mathbf H[n]\) gathers the channel gain magnitudes \(\|\mathbf h_k^u[n]\|\) and \(\|\mathbf h_k^s[n]\|\) of all links. The remaining handover budget of each user is part of the underlying environment state but is not included in the agent's observation. It is maintained by the environment and is enforced through the handover rule described below. Consequently, the agent operates under partial observability.

The action consists of the association matrix $\boldsymbol{c}[n]$ and ISAC-BS selection matrix $\boldsymbol{e}[n]$. Each user with a remaining handover budget samples one serving ISAC-BS from the categorical distribution $\pi_{\theta}(\cdot|s[n],u)$, so that constraint (17e) is satisfied by construction. A user whose budget is exhausted keeps its current serving ISAC-BS, which guarantees constraint (17g) in every realization. If no ISAC-BS is activated for a target, the ISAC-BS with the highest activation probability is selected so that each target is sensed by at least one ISAC-BS. In the evaluated deployments, the capacity threshold is set to $C^{\mathrm{thre}}_k=U$. Constraint (17f) is therefore inactive, and the load of each ISAC-BS is regulated implicitly by the reward, since a congested ISAC-BS generates strong interference and thus a low sum rate. The policy gradient is evaluated at the executed association. The sensing constraint (17b) is incorporated into the reward as a penalty term:

\begin{equation}
r[n]=\sum_{k=1}^{K}\sum_{u=1}^{U}c_k^u[n]\tilde{R}_k^u[n]-\nu \sum_{s=1}^{S}\Big[Q^{s,\mathrm{min}}[n]-\tilde{Q}^{s}[n]\Big]^{+},
\label{eq:reward}
\end{equation}
where $\tilde{R}_k^u[n]$ and $\tilde{Q}^{s}[n]$ are evaluated on a closed-form surrogate of the beamforming stage that replaces the semidefinite beamformers with maximum ratio transmission under a fixed power split. The surrogate largely preserves the ordering of candidate decisions, with a rank correlation of about $0.9$ with the solver, and avoids the semidefinite programs during training. Constraints (17e) and (17g) are enforced by the action rule described above, and constraint (17b) is handled by the reward penalty. The QoS constraint (17c) is imposed at the deployment stage by the beamforming solver, and the required minimum rate on every served link is satisfied provided that a feasible beamforming solution to the original constraints is obtained. Section~\ref{sec:eval} evaluates whether a policy trained using the surrogate retains its performance when evaluated using the beamforming solver.

\subsubsection{Permutation Equivariant Policy}
The policy must operate on varying numbers of users, targets, and ISAC-BSs. We therefore adopt a permutation-equivariant architecture. A shared encoder maps each user's feature row to an embedding, and a second shared encoder does the same for each target. Mean pooling over the embeddings yields a global context vector that summarizes the load and the interference conditions of the deployment. An association head maps each user embedding together with the context to a distribution over the $K$ ISAC-BSs, and a sensing head maps each target embedding to $K$ Bernoulli activation probabilities that realize $\boldsymbol{e}[n]$. A value head estimates the return from the pooled context. All parameters are shared across entities, so the model size is independent of $U$ and $S$, and one forward pass costs $O\big((U+S)d(K+d)\big)$ operations for hidden width $d$. The inference cost, therefore, grows only linearly in $U+S$ for fixed $K$ and $d$, and the measured decision latency stays below half a millisecond across the evaluated sizes (see more details in Section~\ref{sec:eval}).

\subsubsection{Counterfactual Credit Assignment}
At each time slot, all users, $U$, act simultaneously and share one reward. A conventional policy-gradient method assigns the same advantage to every user. Thus, the gradient of each user includes the exploration noise of the other users. Following the counterfactual baseline in \cite{foerster2018counterfactual}, we define a separate advantage for each user, computed from the executed association $\boldsymbol{c}[n]$ through the closed-form surrogate reward in (\ref{eq:reward}):
\begin{equation}
\begin{split}
\text{Adv}_u[n] =&r\big(\boldsymbol{c}[n],\boldsymbol{e}[n]\big)\\ &-\sum_{k=1}^{K}\pi_{\theta}(k|s[n],u)\,
r\big(\mathrm{do}(c^{u}[n]\!\rightarrow\!k), \boldsymbol{c}_{-u}[n], \boldsymbol{e}[n] \big),
\end{split}
\label{eq:cf}
\end{equation}
where $\mathrm{do}(c^u[n]\rightarrow k)$ denotes the intervention that replaces only the serving ISAC-BS of user $u$ with $k$, while the associations of all other users and ISAC-BS selection remain fixed. Unlike the learned centralized critic in \cite{foerster2018counterfactual}, our method computes each counterfactual reward directly from the closed-form surrogate in (\ref{eq:reward}). This removes the approximation error introduced by a learned counterfactual critic. The policy parameters are updated according to
\begin{equation}
\begin{split}
\nabla_{\theta}J = \mathbb{E}\Bigg[\sum_{n=1}^{N}\Bigg(&\sum_{u=1}^{U}\text{Adv}_u[n]\nabla_{\theta}\log\pi_{\theta}\big(c^{u}[n]|s[n],u\big)\\
&+ \text{Adv}[n]\nabla_{\theta} \log\pi_{\theta}\big(\boldsymbol{e}[n]|s[n]\big) \Bigg) \Bigg],
\end{split}
\label{eq:pg}
\end{equation}
where the sensing head uses the generalized advantage estimate $\text{Adv}[n]$ provided by the value head.

\textbf{Proposition 1.}
\textit{Let $\widetilde{\mathbf{s}}[n]$ denote the underlying environment state, including the agent's observation and the remaining handover budgets. Assume that, conditioned on $\widetilde{\mathbf{s}}[n]$, the associations of users with remaining handover budgets are sampled independently, that $\mathbf{e}[n]$ is conditionally independent of these associations, and that the handover rule is a deterministic function of the underlying environment state. Then, for every user $u$ with a remaining handover budget at slot $n$, the counterfactual baseline preserves the expected user-specific score-function gradient of the immediate surrogate reward, i.e.,}
\begin{equation}
\begin{split}
&\mathbb{E}\Big[ \text{Adv}_u[n]\nabla_{\theta} \log\pi_{\theta} \big(c^{u}[n]|s[n],u\big)
\,\big|\,\widetilde{\mathbf{s}}[n] \Big]\\ &= \mathbb{E}\Big[ r\big(\boldsymbol{c}[n],\boldsymbol{e}[n]\big) \nabla_{\theta}
\log\pi_{\theta} \big(c^{u}[n]|s[n],u\big) \,\big|\,\widetilde{\mathbf{s}}[n] \Big].
\end{split}
\label{eq:unbiased}
\end{equation}

\begin{IEEEproof}
Let $\boldsymbol{c}_{-u}[n]$ denote the associations of all users other than $u$, and define
\begin{equation}
\begin{split}
b_u[n] = \sum_{k=1}^{K} \pi_{\theta}(k|s[n],u)\, r\big( \mathrm{do}(c^{u}[n]\!\rightarrow\!k),
\boldsymbol{c}_{-u}[n], \boldsymbol{e}[n] \big).
\end{split}
\end{equation}
Conditioned on $\widetilde{\mathbf{s}}[n]$, $\boldsymbol{c}_{-u}[n]$, and $\boldsymbol{e}[n]$, the baseline $b_u[n]$ does not depend on the sampled action $c^{u}[n]$. Therefore,
\begin{equation}
\begin{split}
&\mathbb{E}\Big[b_u[n]\nabla_{\theta} \log\pi_{\theta} \big(c^{u}[n]|s[n],u\big) \,\big|\, s[n],\boldsymbol{c}_{-u}[n],\boldsymbol{e}[n] \Big]\\&= b_u[n]\sum_{k=1}^{K} \pi_{\theta}(k|s[n],u) \nabla_{\theta}\log\pi_{\theta}(k|s[n],u)\\
&= b_u[n]\sum_{k=1}^{K} \nabla_{\theta}\pi_{\theta}(k|s[n],u)=b_u[n]\nabla_{\theta}(1)=0.
\end{split}
\end{equation}
where we used $\pi_{\theta}\nabla_{\theta}\log\pi_{\theta}=\nabla_{\theta}\pi_{\theta}$ and $\sum_{k}\pi_{\theta}(k|s[n],u)=1$. Since $\text{Adv}_u[n]=r(\boldsymbol{c}[n],\boldsymbol{e}[n])-b_u[n]$, the baseline contributes zero to the expected score-function gradient. Taking the expectation over $\boldsymbol{c}_{-u}[n]$ and $\boldsymbol{e}[n]$ proves (\ref{eq:unbiased}).
\end{IEEEproof}


\begin{algorithm}[t!]
\caption{\strut Causal RL for User Association and ISAC-BS Selection}
\label{alg:causal_rl}
\renewcommand{\algorithmicrequire}{\textbf{Input:}}
\renewcommand{\algorithmicensure}{\textbf{Output:}}
\begin{algorithmic}[1]
\REQUIRE Training/validation deployments $\mathcal{D}_{\mathrm{tr}}$, $\mathcal{D}_{\mathrm{val}}$;
\ENSURE Trained policy $\pi_{\theta^{*}}$;
\STATE Initialize $\theta$ and $\theta^{*} \gets \theta$;
\REPEAT
  \STATE Sample a batch $\mathcal{B} \subset \mathcal{D}_{\mathrm{tr}}$;
  \FOR{$n = 1, \dots, N$}
    \STATE $(\boldsymbol{c}[n], \boldsymbol{e}[n]) \sim \pi_{\theta}$;
  \ENDFOR
  \STATE Compute surrogate rewards via \eqref{eq:reward};
  \STATE Compute counterfactual advantages via \eqref{eq:cf};
  \STATE Update $\theta$ via \eqref{eq:pg};
  \IF{$J_{\mathrm{val}}(\theta) > J_{\mathrm{val}}(\theta^{*})$}
    \STATE $\theta^{*} \gets \theta$;
  \ENDIF
\UNTIL{$J_{\mathrm{val}}(\theta)$ converges};
\STATE \textbf{return} $\pi_{\theta^{*}}$.
\end{algorithmic}
\end{algorithm}
During training, $\text{Adv}_u[n]$ is treated as constant with respect to $\theta$. The handover rule depends only on the underlying environment state and therefore preserves the conditional independence of the sampled associations. For a user with a remaining handover budget, the executed association coincides with the sampled one, and Proposition 1 applies directly. For a user whose handover budget is exhausted, the association is a deterministic function of the underlying environment state. The corresponding score term is retained as a heuristic training signal to encourage the policy to select the association that is actually executed. Similarly, the sensing action rule ensures that at least one ISAC-BS is activated for each target. When the sampled sensing action is modified by this rule, its corresponding score term is treated as a heuristic training signal. Consequently, (39) defines the implemented policy update direction rather than an unbiased estimator of the gradient of the finite-horizon cumulative return. \\ 
\subsubsection{Training and Deployment}
Training requires neither expert demonstrations nor solver calls. The agent learns from the surrogate reward alone, thereby eliminating the label-generation cost required by an imitation approach. Episodes are collected over random deployments, and the update applies gradient clipping with an entropy bonus. The checkpoint with the best validation return is retained. After training, the policy produces the association and sensing-selection decisions through a single forward pass per slot. The beamforming solver then computes the corresponding beamformers. Thus, learning provides a low-latency decision rule for the combinatorial stage, while optimization handles the beamforming stage. The decision latency reported in Section~\ref{sec:eval} includes only the learned combinatorial stage and excludes the subsequent beamforming computation. The overall procedure is summarized in Algorithm 3.
\begin{figure*}[!t]
\centering
\includegraphics[width=\textwidth]{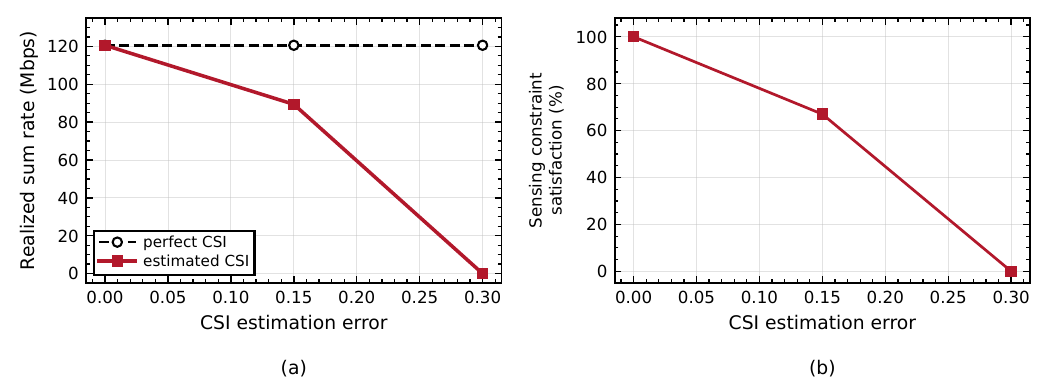}
\caption{Effect of the CSI estimation error when beamforming is designed on estimated channels and realized on the true channels. (a) Realized sum rate. (b) Sensing constraint satisfaction.}
\label{fig:imperfect_csi}
\end{figure*}

\section{Performance Evaluation}
\label{sec:eval}
\begin{figure*}[!t]
\centering
\includegraphics[width=\textwidth]{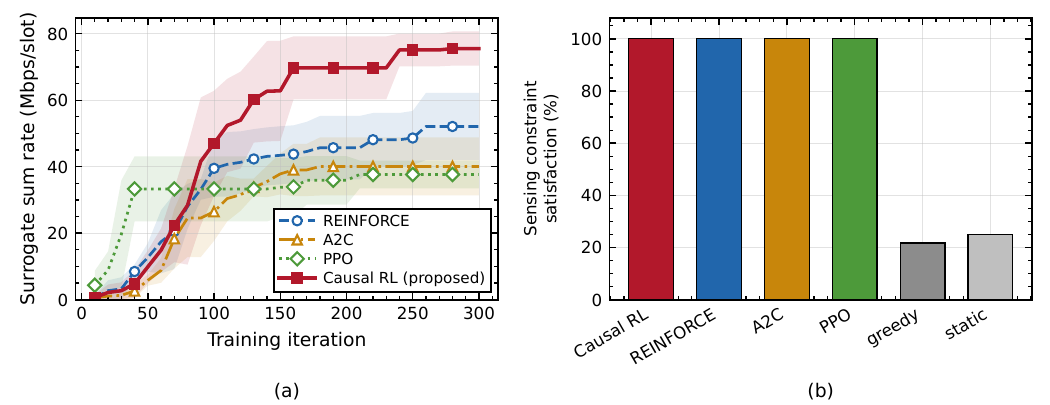}
\caption{Learning algorithms versus reactive baselines at $K=4$ and $U=8$. (a) Sum rate on the surrogate model over training, shown as the mean of five runs with the shaded band marking one standard deviation. (b) Sensing constraint satisfaction under the surrogate evaluation.}
\label{fig:rl_comp}
\end{figure*}
\subsection{Evaluation Methodology}
We consider a square area with side length $566$ m, on which the ISAC-BSs are deployed on a regular grid. The mobility of users and targets is modeled as a Gaussian random walk, in which their spatial positions evolve randomly from one time slot to the next. The users exhibit greater mobility, while the targets move more slowly, with a smaller variance in their per-slot displacement. This mobility model captures the time-varying spatial distribution of users and targets within the considered network. The system operates at a carrier frequency of $28$ GHz over a bandwidth of $10$ MHz. Each ISAC-BS is equipped with $M=4$ antennas and has a power budget of $5$ W. The sensing requirement is set to $Q^{s,\mathbf{min}}=0.02$, and the handover budget is set to $\Psi_u^{\mathbf{max}}=2$ over the horizon. We evaluate four network configurations. The first configuration consists of $K=4$, $U=8$, and $S=3$ over $N=6$ slots. The second configuration consists of $K=6$, $U=16$, and $S=4$ over $N=8$ slots. The third configuration consists of $K=8$, $U=32$, and $S=6$ over $N=8$ slots. The fourth configuration consists of $K=10$, $U=48$, and $S=8$ over $N=8$ slots. The reported results use $10$ unseen test deployments at the two smaller sizes and five at the two larger sizes, with each solver call taking several minutes. The policy is trained on $40$ randomly generated deployments using the Adam optimizer with batches of eight episodes. The learning rate is $3\times10^{-4}$, the penalty weight in (\ref{eq:reward}) is $\nu=10^{3}$, the entropy weight is $0.05$, the advantage estimator uses a discount of $0.98$ with a smoothing of $0.95$, the hidden width is $d=64$, and training runs for $300$ to $400$ iterations. Model selection is performed using $10$ validation deployments, and all reported results are obtained on unseen test deployments. A separate policy is trained for each network configuration. Although the permutation-equivariant architecture is size-invariant and can, in principle, accommodate arbitrary numbers of users and targets, a cross-size zero-shot transfer study is left for future work. The beamformers are computed using the fractional programming solution presented in Section~V-A, and any slot that violates the sensing constraint is assigned a rate of zero. We report the sensing constraint satisfaction, defined as the percentage of slots in which constraint (\ref{b}) is satisfied.

\begin{figure*}[!t]
\centering
\includegraphics[width=\textwidth]{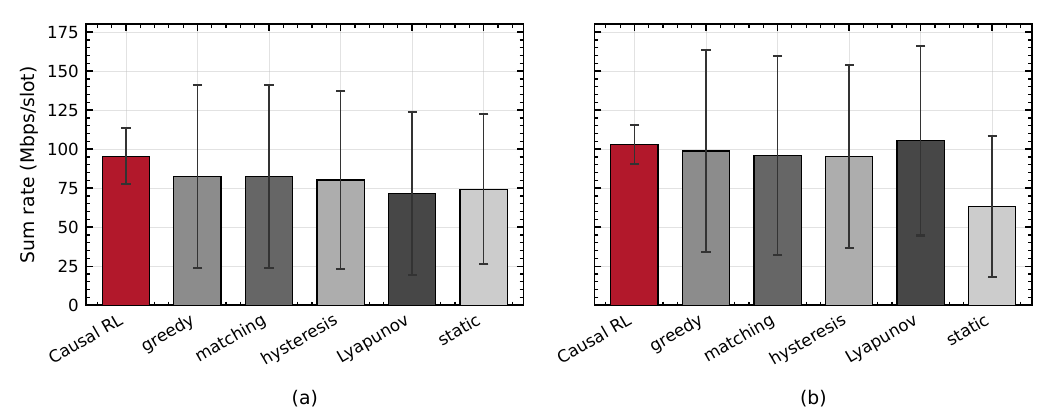}
\caption{Sum rate under the true beamformer on $10$ unseen deployments for (a) $K=4$ and $U=8$ and (b) $K=6$ and $U=16$. Infeasible slots score zero. Error bars show one standard deviation, computed across training runs for the proposed policy in (a) and across deployments otherwise.}
\label{fig:stats}
\end{figure*}

\begin{figure*}[!t]
\centering
\includegraphics[width=\textwidth]{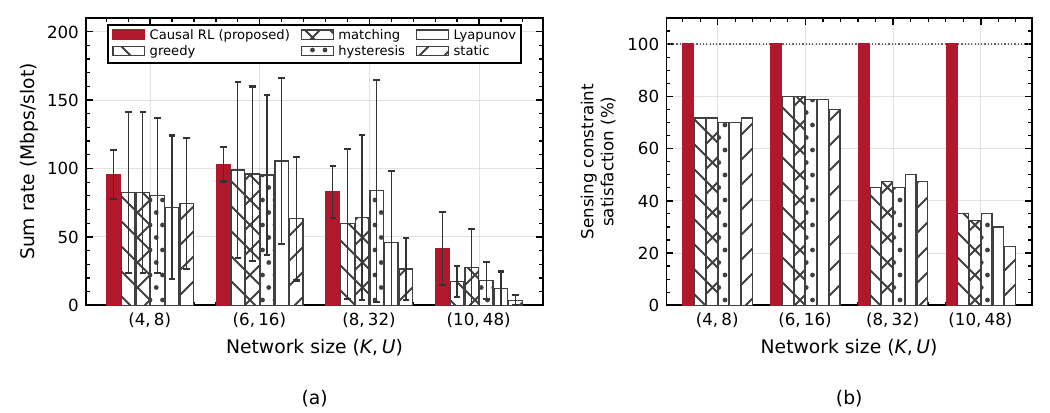}
\caption{Scalability across four network sizes. (a) Sum rate, where error bars show one standard deviation, and infeasible slots score zero. (b) Sensing constraint satisfaction.}
\label{fig:scale3}
\end{figure*}
We compare the proposed method with five reactive baselines and three learning-based baselines. The reactive baselines include a greedy rule that associates each user with its strongest ISAC-BS and assigns the two strongest ISAC-BSs to sense each target; a static variant that retains the initial association; a hysteresis rule inspired by the A3 event defined in cellular standards; a per-slot capacitated Gale--Shapley matching scheme; and a Lyapunov-based scheme that incorporates the handover budget through a drift-plus-penalty formulation. All baselines satisfy the handover budget. The learning-based baselines comprise the Monte Carlo policy-gradient method REINFORCE \cite{williams1992simple}, the advantage actor--critic method A2C \cite{mnih2016asynchronous}, and the proximal policy optimization method PPO \cite{schulman2017proximal}. For a fair performance comparison, each learning-based baseline replaces the causal RL component of the proposed framework, while all other components remain unchanged. In particular, all methods employ the same network architecture and reward function, allowing us to isolate and assess the impact of the proposed causal RL approach on the overall system performance.
\begin{figure*}[!t]
\centering
\includegraphics[width=\textwidth]{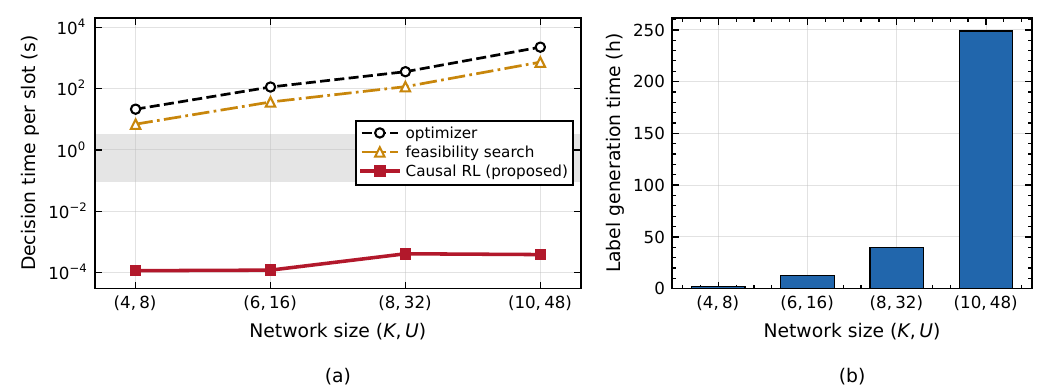}
\caption{ Computational cost of the proposed policy. (a) Per-slot decision time for the association and sensing selection, excluding the beamforming computation common to all methods. The shaded band marks the slot duration. (b) Time to generate the $3200$ expert labels that an imitation approach would require.}
\label{fig:deploy}
\end{figure*} 
\subsection{Communication and Sensing Performance}
Fig.~\ref{fig:imperfect_csi} illustrates the sensitivity of the optimization pipeline to channel estimation errors in a single-slot setting with $Q^{s,\mathrm{min}}=0.05$. When the association, sensing ISAC-BS selection, and beamformers are designed based on estimated channels and the resulting decisions are evaluated on the true channels, the realized sum rate degrades, and the detection guarantee is lost as the estimation error grows. Every method in this paper relies on the same model-based design, so no evaluated scheme is immune to this effect. This observation highlights the sensitivity of the model-based optimization to CSI estimation errors and motivates the investigation of robust decision-making approaches in future work.

Fig.~\ref{fig:rl_comp} isolates the effect of counterfactual credit assignment for the first network size. Causal RL achieves the highest surrogate return, with a best-checkpoint mean of $75.6$ Mbps per slot, which is $45$\% higher than the $52.1$ Mbps achieved by REINFORCE and approximately twice the $40.1$ Mbps and $37.7$ Mbps achieved by A2C and PPO, respectively. The architecture, data, and reward are identical across the four learners, so the gain can be attributed to the per-user counterfactual credit rather than the shared advantage used by REINFORCE, A2C, and PPO. Separating the benefit of the exact baseline from that of a learned counterfactual critic requires a dedicated ablation study, which is left for future work. Every learned policy satisfies the detection constraint in all slots, whereas the reactive rules do so in fewer than one-third of the slots under the surrogate evaluation. Under the true beamformer, the violations decrease (Fig.~\ref{fig:stats}) yet still exceed a quarter of the slots.

Fig.~\ref{fig:stats} compares the methods under the true beamformer on $10$ unseen deployments. On the first network configuration, the proposed policy attains $95.4\pm17.9$ Mbps per slot, averaged over five training runs, and satisfies the detection constraint in every slot. The strongest baseline attains $82.5\pm58.9$ Mbps per slot and satisfies the constraint in only $72$\% of the slots. On the second network configuration, the policy selected using the validation deployments achieves $103.1\pm12.6$ Mbps per slot, matching the best reactive baseline in rate while exhibiting about fivefold lower dispersion and again satisfying the constraint in every slot.

Fig.~\ref{fig:scale3} presents the scaling behavior across the four network sizes for all five reactive baselines. Their sensing constraint satisfaction degrades from about $70$\% at the smallest size to $22$--$35$\% at the largest, whereas the proposed policy maintains $100$\% at every size and attains the highest mean rate at the largest size. At the third size, the hysteresis rule achieves the highest mean rate but exhibits a large dispersion of ±81 Mbps per slot and lower satisfaction of sensing constraints than the proposed policy. The baseline bars are nonmonotonic across the sizes because the configurations differ in the number of ISAC-BSs per target and the load per ISAC-BS, whereas the proposed policy remains robust to these differences. The absolute rates decrease at the larger sizes because the deployment density increases within a fixed area under a fixed power budget, with four antennas per ISAC-BS. This interference-limited operating regime affects all schemes equally.

We also vary the sensing requirement at the first network size. The detection gain in this environment is upper-bounded by $\log(1+\mathbb{P}^1)$, which is approximately $0.59$, and the gain achievable under maximal cooperation has a median near $0.15$. Thus, requirements substantially above 0.1 become increasingly difficult to satisfy under the evaluated network configuration when sensing and communication compete for the available resources. Within this achievable range, the proposed policy satisfies the constraint in every slot at both $Q^{s,\mathbf{min}}=0.02$ and $Q^{s,\mathbf{min}}=0.05$, with rates of $111.6$ and $123.3$ Mbps per slot, respectively. The sweep trains one policy per threshold on five held-out deployments, so its rates are not directly comparable with Fig.~\ref{fig:stats}. The greedy rule remains below $72$ Mbps per slot, and its feasibility decreases from $63$\% to $57$\% as the requirement becomes stricter. The reported operating point, therefore, lies in the binding yet feasible region, indicating that the sensing threshold is not the source of the observed gains.

\subsection{Computational Cost}
Finally, Fig.~\ref{fig:deploy} compares the computational efficiency of the proposed method with that of the baseline algorithms in terms of execution time. Specifically, we measure the time required to determine the user association and sensing selection decisions for a single time slot. The beamforming computation is identical across all methods and is therefore excluded from this comparison. The policy produces a decision in a single forward pass, taking $0.11$ ms at the first size and $0.39$ ms at the largest size, keeping latency below half a millisecond throughout. Decision rules that invoke the solver at decision time require between $7$ s and about $37$ minutes per slot, depending on the network size, estimated from the measured time per solve and the number of solves each rule performs in a slot. Among all evaluated methods, only the proposed policy makes these decisions within the slot duration across all network sizes. Moreover, the policy is trained solely using the surrogate reward. An imitation-based approach would instead require approximately $3200$ labeled solver calls, generating data that takes from approximately $2.4$ hours at the first size to about $250$ hours at the largest size.  
\section{Conclusion}
\label{con}
In this paper, we investigated the joint user association, ISAC-BS selection for cooperative target detection, and beamforming design problem in a DISAC system. To maximize the sum rate of communication users over a finite time horizon while satisfying communication and sensing requirements and per-user handover constraints, we proposed a hybrid optimization and learning approach, namely HOLA-DISAC. The proposed approach combines fractional programming for beamforming design with causal reinforcement learning for user association and ISAC-BS selection. In particular, exact counterfactual credit assignment based on a closed-form beamforming surrogate enables policy training without expert demonstrations or repeated calls to the beamforming solver. Numerical results demonstrate that the proposed learning approach achieves approximately $45$\% higher surrogate return than the strongest conventional policy-gradient baseline at the smallest network configuration. Furthermore, across four evaluated network configurations, the proposed framework satisfies the sensing constraint in every evaluated time slot under perfect CSI while achieving competitive sum rates compared with the reactive baselines. The learned policy determines user association and ISAC-BS selection in less than half a millisecond across all evaluated configurations without expert labels.
\bibliographystyle{IEEEtran}
\bibliography{Ref}

\end{document}